\documentclass[aps, prd, twocolumn, nofootinbib, superscriptaddress]{revtex4}

\usepackage{amsmath, amssymb, bm}
\usepackage{graphicx}
\usepackage{epstopdf}
\usepackage{amsfonts}
\usepackage{amssymb}
\usepackage{amsbsy}
\usepackage{amsmath}
\usepackage{latexsym}
\usepackage{sansmath}
\usepackage{subfigure}
\usepackage{lipsum}
\usepackage{float}
\usepackage{cancel}

\usepackage{bm}
\usepackage{color}

\usepackage{hyperref}

\usepackage{comment}
\usepackage{csquotes}
\usepackage{physics}
\usepackage{accents}

\def\bea {\begin{eqnarray}}
\def\eea {\end{eqnarray}}

\def\lp{\ell_{\rm Pl}}
\def\beq{\begin{equation}}
\def\ee{\end{equation}}
\def\f{\frac}

\begin{document}

\title{The separate universes approach for tensor perturbations in loop quantum cosmology}

\author{Irfan Javed} \email{i.javed@unb.ca}
\affiliation{Department of Mathematics and Statistics, University of New Brunswick, Fredericton, Canada}

\author{Edward Wilson-Ewing} \email{edward.wilson-ewing@unb.ca}
\affiliation{Department of Mathematics and Statistics, University of New Brunswick, Fredericton, Canada}
\affiliation{Department of Physics, McGill University, Montr\'eal, QC, H3A 2T8, Canada}

\begin{abstract}

The separate universes approach is based on the causality condition that interactions are negligible for super-horizon cosmological perturbations. From this starting point, it is possible to derive the dynamics of super-horizon cosmological perturbations from the equations of motion for a lattice of non-interacting homogeneous spacetimes. In this paper, we carry out this procedure for super-horizon tensor perturbations, both in general relativity and in effective loop quantum cosmology. In both cases this process uniquely selects the form of the time-dependent mass function in the equation of motion for super-horizon tensor modes; for effective loop quantum cosmology, this resolves a quantization ambiguity. Then, focusing on effective loop quantum cosmology, we calculate how the tensor perturbations evolve across the non-singular bounce, and show that the tensor-to-scalar ratio is amplified, in some cases significantly, by the bounce if during the bounce the equation of state of the matter field lies between $-1$ and $1$.

\end{abstract}

\maketitle

\section{Introduction}

One of the main challenges in the development of a theory of quantum gravity is the lack of experimental guidance: quantum gravity effects are typically only expected to be important either at the scale of the Planck energy $E_{p} = \sqrt{c^{5}\hbar/G}\sim10^{19}\text{ GeV}$, or when spacetime curvature (as measured by, for example, the Ricci scalar) is of the order of the Planck curvature $R_{p} = c^{3}/G\hbar\sim10^{70}\text{ m}^{-2}$.

There are three physical settings where experimental tests of quantum gravity are expected to be possible, at least in principle: in the very early universe, in the center of a black hole, and in table-top tests relying on gravitationally-induced entanglement \cite{Bose:2017nin, Marletto:2017kzi, Christodoulou:2018cmk}. The third possibility is the only known realistic experimental test for quantum gravity that can be carried out on Earth, and in this case a quantum theory of Newtonian gravity is generally expected to be sufficient to describe the relevant physics; for this reason, this type of experiment even if successful is not expected to provide much guidance for the development of a fundamental theory of quantum gravity. Of the two remaining options, the center of a black hole is hidden behind a horizon, which leaves the early universe as what is likely the best hope for gaining some experimental guidance for quantum gravity.

To make contact with observations of the primordial universe, and in particular with the cosmic microwave background (CMB) that provides the most detailed information available about the early universe, it is necessary for any proposal for a theory of quantum gravity to develop a framework for cosmology, and for cosmological perturbation theory.

Loop quantum cosmology (LQC) is based on applying the quantization techniques of loop quantum gravity (LQG) to cosmological spacetimes. The resulting theory is free of singularities \cite{Bojowald:2001xe}, with the big-bang singularity replaced by a non-singular bounce \cite{Ashtekar:2006wn}; for reviews, see \cite{Ashtekar:2011ni, Li:2023dwy, Ashtekar:2026hbk}. Further, for sharply-peaked quantum states, there exist simple effective equations that provide an excellent approximation to the quantum dynamics \cite{Ashtekar:2006wn, Taveras:2008ke, Rovelli:2013zaa, Diener:2014mia}. Several different approaches have been developed to study cosmological perturbations \cite{Bojowald:2008gz, Wilson-Ewing:2011gnq, Cailleteau:2011kr, Fernandez-Mendez:2012poe, Wilson-Ewing:2012dcf, Cailleteau:2012fy, Agullo:2012fc, Barrau:2014maa}, with some differences due to quantization ambiguities (some of which will be discussed further in Sec.~\ref{samb}). For a recent review of the different approaches to cosmological perturbation theory in LQC and their implications, see \cite{Agullo:2023rqq}.

One such method is the separate universe approach \cite{Salopek:1990jq, Wands:2000dp} based on the causality condition that the range of interactions should be limited by the cosmic horizon, so departures from homogeneity that are only apparent at super-horizon scales cannot interact. Therefore, for super-horizon modes it is only the local value of the perturbation that can affect the local dynamics and interactions (as captured by spatial derivatives, for example) are negligible.

The separate universe method is implemented in LQC by introducing a three-dimensional lattice with a homogeneous cosmological spacetime on each site and neglecting interactions between lattice sites; information about the cosmological perturbations is encoded in the differences between the homogeneous cosmologies, specifically in differences between their scale factors and their Hubble rates. Then, a loop quantization (for a homogeneous cosmological spacetime) is carried out for each lattice site, and the dynamics for the perturbations are extracted by computing how differences in the scale factors and Hubble rates at different lattice sites evolve.
As the only approach studying cosmological perturbations in LQC that does a loop quantization of the perturbations, it can provide valuable insight, and also makes clear proposals on how to resolve some of the quantization ambiguities that arise in other methods used in LQC. The main limitation of the separate universe approach, of course, is that it is only applicable to super-horizon Fourier modes.

In this paper, we will study the effective equations for the system (rather than the quantum equations; a brief discussion concerning the underlying quantum theory is given at the end of Sec.~\ref{squan}). This is a reasonable approximation since super-horizon modes in a contracting universe typically rapidly classicalize \cite{Battarra:2013cha, Colas:2024xjy}, and in the limit of small quantum fluctuations, it is known that effective equations suffice to describe homogeneous cosmologies in LQC (even when the spacetime curvature is Planckian) \cite{Ashtekar:2006wn, Taveras:2008ke, Rovelli:2013zaa, Diener:2014mia}. Here, we make the assumption that the same is true for super-horizon modes, which is justified by the fact that (as explained above) these modes can be described as a lattice of non-interacting homogeneous cosmologies, where the LQC effective equations are known to be accurate when quantum fluctuations are small.

The separate universe approach has been successfully used to describe scalar perturbations in LQC \cite{Wilson-Ewing:2012dcf, Wilson-Ewing:2015sfx} (and also in group field theory condensate cosmology \cite{Gerhardt:2018byq}), and the goal of this paper is to extend the formalism to describe tensor modes in effective LQC. The outline of the paper is as follows. In Sec.~\ref{samb}, there is a discussion of a particular type of quantization ambiguity that arises when studying cosmological perturbations in LQC, and on how this ambiguity can be resolved by applying the separate universe method to LQC. Then, starting from a lattice of Bianchi~I spacetimes, it is shown how to derive the equations of motion for super-horizon tensor perturbations, first for general relativity in Sec.~\ref{sclass} and then for effective LQC in Sec.~\ref{squan}. The resulting LQC effective equations are then used to calculate the evolution of the super-horizon modes across the LQC bounce in Sec.~\ref{sbounce}, assuming matter content with a constant equation of state and, in Sec.~\ref{sr}, to compute how the post-bounce value of the tensor-to-scalar ratio compares to its value before the bounce.

\section{Quantization Ambiguities}
\label{samb}

The equations of motion for linear perturbations on a spatially flat Friedmann-Lema\^itre-Robertson-Walker (FLRW) cosmological spacetime with a scalar field $\phi$ in general relativity are, for scalar perturbations
\beq
v'' - \nabla^2 v - \f{z''}{z} \, v = 0,
\ee
where $v$ is the gauge-invariant Mukhanov-Sasaki variable that describes the scalar perturbations (for details, see, e.g., \cite{Mukhanov:1990me}),
and for tensor perturbations $\epsilon$
\beq \label{tens-class}
\epsilon'' - \nabla^2 \epsilon - \f{a''}{a} \epsilon = 0.
\ee
In these equations, primes denote derivatives with respect to conformal time, while $z = a \phi' / \mathcal{H}$ where $a$ is the scale factor and $\mathcal{H} = a'/a$ is the conformal Hubble rate. Note that both of these equations are those of a Klein-Gordon field with a time-dependent mass $m$, with $m_s^2 = - z''/z$ for scalar perturbations and $m_t^2 = - a''/a$ for tensor perturbations.

To obtain a quantum description of cosmological perturbations, ideally one would start with a full theory of quantum gravity, apply it to cosmological spacetimes with small perturbations, and derive the relevant quantum equations of motion. Since this is currently out of reach, various approximations are needed to make progress; the standard approach is to describe the perturbations as quantum fields on a classical curved background. More recently, within the framework of LQC, a formalism has been developed where the perturbations are treated as quantum fields on a quantum background spacetime \cite{Fernandez-Mendez:2012poe, Agullo:2012sh}.

There are some ambiguities in this approach, both in the underlying details of the formalism as well as in how the `mass terms' $m_s$ and $m_t$ should be treated. While the differences in the formalism raise some important conceptual points, from an observational perspective it is the choice of $m_s$ and $m_t$ that is key \cite{Iteanu:2022zha, Li:2023res, Li:2024xxz, Guillen:2026num, Jamil:2026lgt} and that we will focus on here.

The presence of quantization ambiguities is perhaps most obvious for $m_s^2 = - z''/z$, where it is clearly necessary to make a choice for $z$. Classically, $z = a \phi' / \mathcal{H}$ and, up to irrelevant numerical prefactors, by using the (classical) Friedmann equation $z = \phi' / \sqrt\rho$ also, where $\rho$ is the energy density of the scalar field. While these two expressions are equivalent in the classical theory, they are not in LQC where the Friedmann equation is modified by quantum geometry effects---so, which one should be used? Or should another expression for $m_s$ be used instead, different from both of these (but equal in the classical limit)? A similar ambiguity exists for the choice of $m_t^2$.

One possible way to resolve this ambiguity is through the separate universe picture \cite{Salopek:1990jq, Wands:2000dp}. The key physical input is based on causality: for super-horizon perturbations, the spatial derivatives in the equations of motion should be entirely negligible. The perturbations can be discretized on a lattice of (compact) homogeneous geometries, where the inhomogeneities are captured by differences in the homogeneous geometries at different lattice sites, and the size of the homogeneous geometries determines which wavelengths are captured by the lattice. Note that for small cosmological perturbations, the differences between the homogeneous geometries at different lattice sites will also be small. Although in general one might expect there to be interactions between nearby lattice sites, 
for super-horizon wavelengths, due to causality the interactions are negligible and can safely be ignored; as a result each homogeneous geometry evolves independently and separately of the others (hence the name `separate universes'). Then, if the dynamics (of the homogeneous spacetime) at each lattice site is known, it will uniquely fix the dynamics of the super-horizon perturbations (in particular, selecting the functional form of $m_s^2, m_t^2$), since these are extracted from differences between scale factors and Hubble rates at different lattice sites.

The limit where a Fourier mode's wavelength $2 \pi a(t)/k$ is much larger than the size of the cosmological horizon, classically, corresponds to $k^2 \ll z''/z$ and $k^2 \ll a''/a$ so in this limit $v'' - (z''/z) v \approx 0$ and $\epsilon'' - (a''/a) \epsilon \approx 0$. As expected, the limit of negligible interactions agrees with the regime where the $k^2$ terms coming from spatial derivatives are negligible in the Klein-Gordon equations for the scalar and tensor modes. In this limit, in classical general relativity it is possible to derive $m_s^2 = -z''/z$ from a lattice of `separate' FLRW cosmologies using only the Friedmann equations \cite{Wilson-Ewing:2015sfx}, and $m_t^2 = -a''/a$ from a lattice of `separate' Bianchi~I cosmologies, as shown in Sec.~\ref{sclass}. These results suggest that it should similarly be possible to determine $m_s^2$ and $m_t^2$ for LQC, in the limit that the $k^2$ is negligible, from known results for FLRW and Bianchi~I spacetimes in LQC, and in this way resolve the ambiguity in the choice of $m_s^2$ and $m_t^2$ discussed above. (There may also be LQC corrections to the $k^2$ term that vanish in the classical limit, but the separate universe approach is blind to modifications of this type.)

This has been done successfully in effective LQC for scalar perturbations where, for super-horizon modes, the separate universe approach uniquely gives \cite{Wilson-Ewing:2015sfx}
\beq \label{scal}
v_k'' - \f{z_{LQC}''}{z_{LQC}} \, v_k = 0,
\ee
with $z_{LQC} = a \phi' / \mathcal{H}$. (As a technical point, note that $z_{LQC}$ diverges at the bounce where $\mathcal{H}=0$, and this causes $v_k$ to diverge also; however, the divergence in $v$ is not a physical divergence---rather, a variable more closely related to observations is, for example, the comoving curvature perturbation $\mathcal{R} = v/z$ which remains finite throughout its entire evolution, including at the bounce.)

The main goal of this paper is to extend the separate universe approach to describe tensor perturbations (for super-horizon modes) in LQC. First, we will show how to derive \eqref{tens-class}, in the long-wavelength limit, in classical general relativity from a lattice of non-interacting Bianchi~I cosmologies, and after that apply the same methods to LQC.

\section{Classical Theory}
\label{sclass}

It is instructive to first apply the separate universe method to tensor modes in classical general relativity. In this section, we present these calculations for a spatially flat FLRW spacetime minimally coupled to a scalar field $\phi$ with arbitrary potential $V(\phi)$. The line element for the background metric $\bar g_{ab}$ is
\begin{equation} \label{ds-bg}
ds^{2} = -dt^{2}+a(t)^{2}d\mathbf{x}^{2}.
\end{equation}
For simplicity, we assume the spacetime to have the topology $\mathbb{R}\times\mathbb{T}^{3}$, and then the Cartesian coordinates can be chosen such that the $x^{i}\in[0, 1)$.

To extract the long-wavelength equations of motion for linear tensor perturbations, it is sufficient to only consider a `$+$' polarization mode oriented along the $x^{3}$ axis in the spatial part of the metric; this is because the $+$ and $\times$ polarizations are related through a rotation, as are modes aligned along different directions, and therefore their equations of motion must be the same (since the background spacetime is isotropic). For this reason, it is sufficient to derive the equation of motion for one mode, since the same equation of motion will hold for all modes.

Writing the metric as $g_{ab} = \bar g_{ab} + h_{ab}$, where $\bar g_{ab}$ is the background metric shown in \eqref{ds-bg} and $h_{ab}$ contains the $+$ tensor polarization mode along the $x^3$ direction (truncated to linear order in perturbation theory), $h_{ab}$ has the form
\begin{equation}
h(t, \mathbf{x}) = \begin{bmatrix}
0~ & 0 & 0 & \,0\\
0~ & 2a(t)\epsilon(t, \mathbf{x}) & 0 & \,0\\
0~ & 0 & -2a(t)\epsilon(t, \mathbf{x}) & \,0\\
0~ & 0 & 0 & \,0
\end{bmatrix},
\end{equation}
where the condition $\abs{\epsilon(t, \mathbf{x})}\ll a(t)$ is required for the tensor perturbation to be small.

In this case, to linear order in perturbation theory (so assuming that all terms of order $\epsilon^2$ are negligible), the line element for $g_{ab}$ can be written as
\begin{equation}
ds^2 = -dt^2 + \sum_{i=1}^3 a_i(t)^2 (dx^i)^2
\end{equation}
where $a_1(t) = a(t) + \epsilon(t, \mathbf{x}), a_2(t) = a(t) - \epsilon(t, \mathbf{x})$, and $a_3(t) = a(t)$.

Now, we focus on long-wavelength perturbations, so that $h(t, \mathbf{x})$ is comprised solely of Fourier modes whose physical wavelength is much larger than the Hubble horizon. In this truncation to `separate universe modes', causality requires that interactions can be ignored (since inhomogeneities are only present are super-horizon scales). Because of this, if the spatial slice of the spacetime is discretized on a lattice with $n_{\text{tot}} = 1/\ell_{n}^{3}$ cubes, such that each cube has a physical edge length $a(t)\ell_{n}$ greater than the Hubble horizon, then interactions between cubes can safely be ignored. On such a lattice, the line element in each cube is
\begin{equation} \label{bianchiI}
ds_n^2 = -dt^2 + \sum_{i=1}^3 a_{i,n}(t)^2 (dx^i)^2,
\end{equation}
where $n = 1, \ldots, n_{\text{tot}}$ labels the cells, the directional scale factors in each cell are
\begin{align} \label{dsfactors}
a_{1,n}(t) = a(t) + \epsilon_n(t), \quad & \quad 
a_{2,n}(t) = a(t) - \epsilon_n(t), \nonumber \\
a_{3,n}(t) &= a(t);
\end{align}
and
\begin{equation*}
\epsilon_{n}(t) = \frac{1}{\ell_{n}^{3}}\int_{n}d^{3}x \: \epsilon(t, \mathbf{x})
\end{equation*}
is the average value of $\epsilon(t, \mathbf{x})$ in the cell $n$.
It is worth emphasizing that the shortest wavelength that can be resolved in this discretization is $2\ell_{n}$ in comoving coordinates (so the maximal wavenumber is $k_{\text{max}} = 1/2\ell_{n}$): the separate universes paradigm relates $\epsilon_{n}(t)$ only to the long-wavelength super-horizon modes $\epsilon_{\mathbf{k}}(t)$ that satisfy $\| \mathbf{k} \| \leq k_{\text{max}}$.

Each of the cubes in this lattice is called a separate universe patch \cite{Wilson-Ewing:2015sfx}, and (since there are no interactions between different patches) the cubes all evolve independently of the others. Further, since in this discretization each patch is homogeneous, with a Bianchi~I metric, in the absence of interactions the dynamics for each patch must simply be given by the Einstein equations for the Bianchi~I metric: this is the key point that ultimately makes it possible to derive the equations of motion for the super-horizon tensor perturbations as shown next.

\subsection{Einstein Equations}

Assuming the matter content is a minimally coupled scalar field with potential $V(\phi)$, one of the Einstein equations for the Bianchi~I spacetime is
\begin{equation}
\frac{\ddot{a}_{1}}{a_{1}}+\frac{\ddot{a}_{3}}{a_{3}}+\frac{\dot{a}_{1}}{a_{1}}\frac{\dot{a}_{3}}{a_{3}} = -8\pi Gp,
\label{press_2}
\end{equation}
where dots denote derivatives with respect to $t$.
For linear perturbations, tensor and scalar modes decouple so perturbations in the pressure $p$ (which affect scalar modes only) can be ignored. Then, substituting $a_{1, n} = a+\epsilon_n$ and $a_{3, n} = a$ gives, keeping only terms that are linear in perturbations,
\begin{equation} \label{cl-eps}
\ddot{\epsilon}_{n}+ H\dot{\epsilon}_{n} - \left( \frac{\ddot{a}}{a} + H^2 \right), \epsilon_{n} = 0
\end{equation}
where $H = \dot{a}/a$ is the Hubble rate. Dropping the index $n$ and transforming to conformal time $\eta$, related to proper time by $dt = a \, d\eta$, gives the usual equation for long-wavelength tensor perturbations
\beq \label{cl-eps-con}
\epsilon'' - \f{a''}{a} \, \epsilon = 0,
\ee
where, as in Sec.~\ref{samb}, primes denote a derivative with respect to $\eta$.
While this equation has been derived here for a tensor mode with $+$ polarization oriented along the $x^{3}$ axis, the same equation of motion holds for all long-wavelength tensor perturbations, no matter the polarization or the orientation; this is guaranteed since different polarizations and orientations are related by rotations, and the background FLRW spacetime is invariant under rotations.

\subsection{Ashtekar-Barbero Variables}

Before moving on to LQC, it is helpful to repeat the classical calculation in terms of the same variables used in LQC, namely the Ashtekar-Barbero connection and the densitized triad.

The symmetries of the Bianchi~I spacetime make it possible to choose the densitized triad and the connection to have a diagonal form, namely $E^a_i = p_i (\partial/\partial x^i)^a$ and $A_a^i = c^i ({\rm d} x^i)_a$, with no sum over the repeated $i$, and
\begin{equation}
p_{1} = a_{2}a_{3}, \quad
p_{2} = a_{1}a_{3},\quad
p_{3} = a_{1}a_{2}.
\label{ps}
\end{equation}
The Ashtekar-Barbero connection and the densitized triad are canonically conjugate variables, and have the Poisson brackets
\beq \label{poisson}
\{c^i, p_j\} = 8 \pi G \gamma \delta^i_j.
\ee

In the separate universe picture considered here, each cell $n$ corresponds to a homogeneous Bianchi~I spacetime so there is a sextuple $(p_{i,n}, c^i_n)$ for each cell $n$. Further, since we are considering small tensor perturbations on an FLRW background, it follows that we can split each of these terms into a (time-dependent) background value and a perturbation, so $p_{i,n} = \bar p_i + \delta p_{i,n}$ and $c^i_n = \bar c^i + \delta c^i_n$. Further, the background being isotropic implies that $\bar p_i = \bar p$ and $\bar c^i = \bar c$.

Using \eqref{dsfactors}, it follows that $\bar p_i = a^2$ and
\begin{equation}
\delta p_{1,n} = -a \, \epsilon_{n}, \qquad
\delta p_{2,n} = a\, \epsilon_{n}, \qquad
\delta p_{3,n} = 0.
\label{p1s}
\end{equation}
Again assuming that the matter content is a scalar field $\phi$ with potential $V(\phi)$, the Hamilton equations of motion for the Bianchi~I spacetime are then \cite{Ashtekar:2009vc}
\begin{equation}
\frac{dp_{1}}{dt} = \sqrt{\frac{p_{1}}{\gamma^2 p_2 p_3}}(p_{2}c^{2}+p_{3}c^{3}),
\label{pdots}
\end{equation}
\begin{equation}
\frac{dc^{1}}{dt} = -\frac{c^{1}(p_{2}c^{2}+p_{3}c^{3})}{\gamma \sqrt{p_1 p_2 p_3}}+8\pi G\gamma \sqrt{ \f{p_{2}p_{3}}{p_1}} V(\phi),
\label{cdots}
\end{equation}
and cyclic permutations in the indices $1,2,3$ of these two equations; here $\gamma$ is the Barbero–Immirzi parameter.
From \eqref{pdots}, it follows that
\begin{equation}
c^{1} = \gamma \frac{da_{1}}{dt}, \quad 
c^{2} = \gamma \frac{da_{2}}{dt}, \quad 
c^{3} = \gamma \frac{da_{3}}{dt}.
\label{cs}
\end{equation}

Applying this and \eqref{dsfactors} to each of the separate universe patches, then $\bar c^i = \gamma \, da/dt$ and
\begin{equation} \label{c1s}
\delta c^1_n = \gamma \frac{d\epsilon_{n}}{dt}, \quad
\delta c^2_n = -\gamma \frac{d\epsilon_{n}}{dt}, \quad
\delta c^3_n = 0.
\end{equation}
Then, splitting \eqref{cdots} into the background piece
\beq \label{back-c}
\f{\ddot{a}}{a} = -2 H^2 + 8 \pi G V(\phi),
\ee
and the linearized equation (so dropping all terms that are higher powers in $\epsilon$) for each $\epsilon_n$ is
\beq
\ddot{\epsilon}_n + H \dot{\epsilon}_n + H^2 \epsilon_n - 8 \pi G V(\phi) \epsilon_n = 0,
\ee
where there is no perturbation from $V(\phi)$ since we are focusing on tensor perturbations (the perturbation in $V(\phi)$ contributes to scalar perturbations only).

Finally, using \eqref{back-c} to substitute for $V(\phi)$, the equation for $\epsilon_n$ becomes
\beq
\ddot{\epsilon}_n + H \dot{\epsilon}_n - \left( \f{\ddot{a}}{a} + H^2 \right) \epsilon_n = 0,
\ee
which of course agrees with \eqref{cl-eps}, and again gives the usual equation \eqref{cl-eps-con} for long-wavelength tensor modes upon transforming to conformal time.

\section{Loop quantum cosmology}
\label{squan}

As explained above, the separate universe approach is only applicable for super-horizon perturbations. Further, the quantum geometry effects only become significant close to the bounce, so it is sufficient to focus on deriving LQC corrections near the bounce (away from the bounce, standard quantum field theory techniques on a curved background suffice). Since super-horizon modes in a contracting (pre-bounce) universe typically rapidly classicalize \cite{Battarra:2013cha, Colas:2024xjy}, it is therefore possible to safely neglect quantum fluctuations, and consider only the LQC effective dynamics which can be trusted precisely when quantum fluctuations are negligible \cite{Ashtekar:2006wn, Taveras:2008ke, Rovelli:2013zaa, Diener:2014mia}; this is what we will do for the remainder of the paper.

As in Sec.~\ref{sclass}, a background (spatially flat) FLRW spacetime with super-horizon tensor perturbations, in the $+$ polarization and oriented along the $x^3$ axis, will be described in the separate universe picture as a lattice of non-interacting cells, each with a Bianchi~I metric, and where the dynamics of each cell are determined by the LQC effective equations. Just as in the classical case, assuming that the differences are small between the homogeneous geometries in different patches, it follows that $p_{i,n} = \bar p_i + \delta p_{i,n}$ and $c^i_n = \bar c^i + \delta c^i_n$, where $\bar p_i = \bar p = a^2$ and $\bar c^i = \bar c$, and from \eqref{dsfactors} and \eqref{ps},
\begin{equation}
\delta p_{1,n} = -a \, \epsilon_{n}, \qquad
\delta p_{2,n} = a\, \epsilon_{n}, \qquad
\delta p_{3,n} = 0.
\end{equation}

In each cell, the LQC effective dynamics for the Bianchi~I spacetime are generated by the effective Hamiltonian constraint $\mathcal{C}^{\text{eff}} = \mathcal{C}^{\text{eff}}_g + \mathcal{C}^{\text{eff}}_m = 0$, with \cite{Ashtekar:2009vc}
\begin{align}
\mathcal{C}^{\text{eff}}_g =&\, -\frac{\sqrt{p_{1}p_{2}p_{3}}}{8\pi G\gamma^{2}\Delta}\Big(\sin\bar{\mu}_{1}c^{1} \, \sin\bar{\mu}_{2}c^{2}
+\sin\bar{\mu}_{1}c^{1}\,\sin\bar{\mu}_{3}c^{3} \nonumber \\
&\: \qquad \qquad \qquad  +\sin\bar{\mu}_{2}c^{2}\,\sin\bar{\mu}_{3}c^{3}\Big), \\
\mathcal{C}^{\text{eff}}_m =& \, \frac{p_{\phi}^{2}}{2\sqrt{p_{1}p_{2}p_{3}}}+\sqrt{p_{1}p_{2}p_{3}} \, V(\phi),
\end{align}
where $\Delta = 4\sqrt{3}\pi\gamma G\hbar$ is the minimal non-zero area eigenvalue in loop quantum gravity and
\begin{equation}
\bar{\mu}_{1} = \sqrt{\frac{p_{1}\Delta}{p_{2}p_{3}}}, \quad
\bar{\mu}_{2} = \sqrt{\frac{p_{2}\Delta}{p_{1}p_{3}}}, \quad
\bar{\mu}_{3} = \sqrt{\frac{p_{3}\Delta}{p_{1}p_{2}}}.
\label{mus}
\end{equation}
Then, the effective equations of motion for $c^{i}, p_{i}$ in each cell are derived from the effective constraint $\mathcal{C}^{\text{eff}}$ in the usual manner, using $df/dt = \{f, \mathcal{C}^{\text{eff}}\}$ for any function $f$ on phase space, with the basic Poisson brackets \eqref{poisson}, so
\begin{equation} \label{eff-p}
\frac{dp_{1}}{dt} = \frac{p_{1}}{\gamma\sqrt{\Delta}}\cos\bar{\mu}_{1}c^{1}(\sin\bar{\mu}_{2}c^{2}+\sin\bar{\mu}_{3}c^{3}),
\end{equation}
\begin{align} \label{eff-c}
\frac{dc^{1}}{dt} =&\:-\frac{1}{\gamma \Delta} \sqrt \f{p_2 p_3}{p_1}
\Big(\sin\bar{\mu}_{1}c^{1} \sin\bar{\mu}_{2}c^{2} \nonumber \\
&\:\ \ \ \ \ \ \ \ \ \ \ +\sin\bar{\mu}_{1}c^{1}\sin\bar{\mu}_{3}c^{3}
+\sin\bar{\mu}_{2}c^{2}\sin\bar{\mu}_{3}c^{3} \nonumber \\
&\:\ \ \ \ \ \ \ \ \ \ \ +\frac{\bar{\mu}_{1}c^{1}}{2}\cos\bar{\mu}_{1}c^{1}(\sin\bar{\mu}_{2}c^{2}+\sin\bar{\mu}_{3}c^{3}) \nonumber \\
&\:\ \ \ \ \ \ \ \ \ \ \ -\frac{\bar{\mu}_{2}c^{2}}{2}\cos\bar{\mu}_{2}c^{2}(\sin\bar{\mu}_{1}c^{1}+\sin\bar{\mu}_{3}c^{3}) \nonumber \\
&\:\ \ \ \ \ \ \ \ \ \ \ -\frac{\bar{\mu}_{3}c^{3}}{2}\cos\bar{\mu}_{3}c^{3}(\sin\bar{\mu}_{1}c^{1}+\sin\bar{\mu}_{2}c^{2})\Big) \nonumber \\
&\:+8\pi G\gamma \sqrt\f{p_{2}p_{3}}{p_1} V(\phi),
\end{align}
and cyclic permutations in the indices 1, 2, 3.

The LQC effective dynamics of the background FLRW spacetime are obtained by setting $p_i=\bar p=a^2$ and $c^i=\bar c$. First, $\mathcal{C}^{\text{eff}}_g + \mathcal{C}^{\text{eff}}_m = 0$ for the background spacetime gives
\begin{equation} \label{const-sin2}
\sin^{2}(\bar{\mu} \bar c) = \frac{8\pi G\gamma^{2}\Delta}{3}\left(\frac{p_{\phi}^{2}}{2a^{6}}+V(\phi)\right) = \frac{\rho}{\rho_{c}},
\end{equation}
where $\bar{\mu} = \sqrt{\Delta / a}$, $\rho = p_{\phi}^{2}/2a^{6}+V(\phi)$ and $\rho_{c} = 3/(8\pi G\gamma^{2}\Delta)$, and the LQC effective equations of motion for the background are, from \eqref{eff-p},
\begin{equation}
H = \f{1}{a} \frac{da}{dt} = \frac{1}{\gamma\sqrt{\Delta}} \cos(\bar\mu \bar c)\sin(\bar\mu \bar c),
\label{bg1}
\end{equation}
and from \eqref{eff-c},
\begin{equation}
\!\! \frac{d\bar c}{dt} = -\frac{a}{\gamma \Delta} \left( 3\sin^{2}\bar\mu \bar c-\f{\bar\mu \bar c}{2} \sin 2\bar\mu \bar c \right)
+8\pi G \gamma \, a \, V(\phi).
\label{bg2}
\end{equation}

Expanding \eqref{eff-p} and keeping terms linear in $\epsilon$ and $\delta c^i$ gives, for $dp_{3,n}/dt$,
\beq
\delta c^3_n \,\, \sin^2 \! \f{\sqrt\Delta \bar c}{a}  = \f{\delta c^1_n + \delta c^2_n}{2} \cos^2 \! \f{\sqrt\Delta \bar c}{a},
\ee
and the same linearization for the combination $dp_{1,n}/dt + dp_{2,n}/dt$ gives
\beq
(\delta c^1_n + \delta c^2_n) \sin^2 \! \f{\sqrt\Delta \bar c}{a} = \f{\delta c^1_n + \delta c^2_n + 2 \delta c^3_n}{2}  \cos^2 \! \f{\sqrt\Delta \bar c}{a},
\ee
implying that
\beq \label{perts-c}
\delta c^1_n = -\delta c^2_n, \qquad
\delta c^3_n = 0.
\ee
This result can also be expected from the fact that $(c^{i}_n, p_{i,n})$ form a canonical pair so the perturbation in $c^i_n$ must be of the same general form as for $p_{i,n}$. Given $\delta c^1_n = -\delta c^2_n$, it is convenient to define $\delta c_n$ as
\beq
\delta c_n = -\delta c^1_n = \delta c^2_n.
\ee

In terms of $\delta c_n$, the linearized equation for $dp_{1,n}/dt$ gives
\beq
\delta c^{n} = \f{H\epsilon_{n} - \dot{\epsilon}_{n}}{1 + \sin^2 \bar\mu \bar c} - \f{\bar c \, \epsilon_{n}}{a},
\ee
and this expression can be simplified by replacing $\sin^2 \bar\mu \bar c$ by $\rho/\rho_c$ from \eqref{const-sin2},
\beq \label{delta-c-eff}
\delta c^{n} = \f{H\epsilon_{n} - \dot{\epsilon}_{n}}{1 + \rho/\rho_c} - \f{\bar c \, \epsilon_{n}}{a}.
\ee

Next, linearizing \eqref{eff-c} gives (after again using $\sin^2 \bar\mu \bar c = \rho/\rho_c$)
\begin{align}
\dot{\delta c}^{n} =& \, \left( \f{3}{\Delta} \sin^2 \bar\mu \bar c - \f{\bar\mu \bar c}{2} \sin 2 \bar\mu \bar c \right) \epsilon_{n} \nonumber \\ &
+ \left( \Big(1 + \f{\rho}{\rho_c} \Big) \f{\bar c}{a} - \f{1}{\sqrt\Delta} \sin 2\bar\mu \bar c \right) \left( \f{\bar c \, \epsilon_{n}}{a} + \delta c^{n} \right) \nonumber \\ &
- 8 \pi G \gamma V(\phi)\epsilon_{n}.
\end{align}
Then, first isolating $V(\phi)$ in \eqref{bg2} and substituting that expression into this equation, and next evaluating $\dot{\delta c}_n$ from \eqref{delta-c-eff} and substituting that into the left side of this equation gives
\beq
\ddot{\epsilon}_{n}
+ \left( H - \f{\dot{\rho}/\rho_c}{1+\rho/\rho_c} \right) \dot\epsilon_{n}
- \left( \f{\ddot{a}}{a} + H^2 - \f{H\dot{\rho}/\rho_c}{1+\rho/\rho_c} \right) \epsilon_{n} = 0.
\ee
Switching to conformal time,
\beq
\left(\f{\epsilon_{n}}{\sqrt{1 + \rho/\rho_c}}\right)''
- \f{(a/\sqrt{1+\rho/\rho_c}\,)''}{a/\sqrt{1+\rho/\rho_c}}
\cdot \f{\epsilon_{n}}{\sqrt{1 + \rho/\rho_c}} = 0,
\ee
or, more concisely and dropping the $n$ subscript,
\begin{equation}
\tilde{\epsilon}''-\frac{\tilde{a}''}{\tilde{a}}\tilde{\epsilon} = 0,
\label{tmodes_evo}
\end{equation}
where $\tilde{\epsilon} = \epsilon/\sqrt{1+\rho/\rho_{c}}$ and $\tilde{a} = a/\sqrt{1+\rho/\rho_{c}}$.

This is the LQC effective equation of motion for super-horizon tensor modes that is uniquely selected by the separate universe approach: there is no ambiguity in the choice of $m_t^2 = -\tilde a''/\tilde a$. Further, it is interesting that, compared to the classical equation, there is also another modification where $\epsilon$ is replaced by $\tilde \epsilon = \epsilon / \sqrt{1 + \rho/\rho_c}$. Just as for the calculation in Sec.~\ref{sclass} for classical general relativity, this equation of motion was derived for a tensor mode with $+$ polarization oriented along the $x^3$ axis, but the same equation must hold for all (super-horizon) tensor modes due to invariance under rotations.

Finally, it is worth mentioning that while we have focused on the effective theory here, a quantum description is equally possible. To quantize the system (corresponding to a background FLRW spacetime with super-horizon tensor perturbations in the $+$ polarization oriented along the $x^3$ axis), it is sufficient to consider a lattice of non-interacting homogeneous Bianchi~I spacetimes, that can each be loop quantized following the standard procedure \cite{Ashtekar:2009vc}, with (i) the added constraint that in each cell $p_3 = \tfrac{1}{2}(p_1 + p_2)$ so it is sufficient to describe the state in each cell (for example) by $|\bar p_n, \delta p_n\rangle$, and (ii) restrict attention to states where $\langle |\bar p_n| \rangle$ is the same in all cells and where $\langle |\delta p_n| \rangle \ll \langle |\bar p_n| \rangle$ in all cells. (The absolute values are necessary since Bianchi~I states in LQC are symmetric under the parity transformations $p_i \to -p_i$.) Then there is a scalar constraint operator for each cell, corresponding to the LQC Hamiltonian constraint operator for Bianchi~I \cite{Ashtekar:2009vc}, and the quantum dynamics can be implemented relationally with respect to an appropriate matter field, with the quantum Hamiltonian constraint operator for the system being given by the sum of the scalar constraint operators for each cell.

\section{Evolution across the bounce}
\label{sbounce}

Knowing the LQC effective equation \eqref{tmodes_evo}, it is now possible to compute how long-wavelength tensor perturbations evolve across the LQC bounce. It is important to keep in mind that this is an effective equation that can only be trusted in the absence of quantum fluctuations, but this does not significantly restrict its applicability to super-horizon modes since these typically rapidly classicalize in a contracting spacetime \cite{Battarra:2013cha, Colas:2024xjy}.

First, let's consider the background. For simplicity, we will assume the dominant matter field during the bounce has a constant equation of state $\omega = p/\rho$, with $\omega > -1$; these assumptions are merely to simplify the calculation and could be relaxed.
In this case, the solution for the scale factor to the LQC Friedmann equation is \cite{Wilson-Ewing:2015sfx}
\begin{equation}
a(t) = \Big( 6\pi G\rho_{c}(1+\omega)^{2}t^{2}+1 \Big)^\f{1}{3+3\omega},
\end{equation}
where the constants of integration are chosen such that the bounce occurs at $t = 0$ and $a(0) = 1$. Given these choices, the energy density of the matter field is
\begin{equation}
\rho(t) = \frac{\rho_{c}}{a(t)^{3(1+\omega)}}.
\end{equation}

For the super-horizon tensor perturbations, let's start with briefly reviewing the solution in classical general relativity on a contracting (spatially flat) FLRW background. The solution to \eqref{cl-eps-con} is
\begin{equation}
\epsilon_{\rm cl}(\eta) = a_{\rm cl}(\eta)\left(A+B\int\frac{d\eta}{a_{\rm cl}(\eta)^{2}}\right),
\end{equation}
where $a_{\rm cl}(\eta)$ in this case is the classical expression for the scale factor, and $A$ and $B$ are constants to be fixed by the initial conditions. This solution can be expressed in terms of $t$ through $dt = a \, d\eta$,
\begin{equation}
\epsilon_{\rm cl}(t) = a_{\rm cl}(t)\left(A+B\int\frac{dt}{a_{\rm cl}(t)^{3}}\right),
\label{tmodes_apx}
\end{equation}
where $a_{\rm cl}(t) = (\alpha t^2)^{1/(3+3\omega)}$, with $\alpha = 6\pi G\rho_{c}(1+\omega)^{2}$, so the integral is easily evaluated giving
\begin{equation}
\epsilon_{\rm cl}(t) = A (\alpha t^2)^\f{1}{3+3\omega}+\f{B}{\sqrt\alpha} \cdot \f{1+\omega}{1-\omega} \cdot (\alpha t^2)^{-\f{1-3\omega}{6+6\omega}}.
\label{befbncw-1+1}
\end{equation}

This is the classical solution for super-horizon tensor modes in the contracting pre-bounce era, and a similar calculation gives the solution for the LQC effective dynamics. The general solution to \eqref{tmodes_evo} is
\begin{equation}
\tilde{\epsilon}(\eta) = \tilde{a}(\eta)\left(C+D\int\frac{d\eta}{\tilde{a}(\eta)^{2}}\right),
\end{equation}
where $C$ and $D$ are constants to be fixed by the initial conditions. Again, the integral can be expressed in terms of $t$ via the relation $a\,d\eta = dt$, and giving the solution in terms of $\epsilon$ rather than $\tilde\epsilon$, see \eqref{tmodes_evo},
\begin{equation}
\epsilon(t) = a(t)
\left[C+D\int\frac{dt}{a(t)^{3}}\left(1+\frac{\rho(t)}{\rho_{c}}\right)\right],
\label{tmodes_prp}
\end{equation}
and the integral in \eqref{tmodes_prp} can be evaluated in terms of hypergeometric functions,
\begin{equation*}
t \left( {}_{2}F_{1}\Big(\frac{1}{2}, \frac{1}{1+\omega}; \frac{3}{2}; -\alpha t^{2}\Big) 
+ {}_{2}F_{1}\Big(\frac{1}{2}, \frac{2+\omega}{1+\omega}; \frac{3}{2}; -\alpha t^{2}\Big) \right),
\end{equation*}
where as above $\alpha = 6\pi G\rho_{c}(1+\omega)^{2}$.

To make contact with the classical solution, where $A$ and $B$ have been fixed by some initial conditions far before the bounce when LQC effects are negligible, take the limit $t\ll-1/\sqrt{6\pi G\rho_{c}}$,
\begin{align}
\epsilon(t) =&\: \left(C - \sqrt\f{\pi}{4\alpha} \, \Gamma_T D \right) (\alpha t^2)^\f{1}{3+3\omega} \nonumber \\ &\: \qquad \quad
+ \f{D}{\sqrt\alpha} \cdot \f{1+\omega}{1-\omega} \cdot (\alpha t^2)^{-\f{1-3\omega}{6+6\omega}},
\end{align}
where $\Gamma_T$ is shorthand for the following combination of Gamma functions:
\beq
\Gamma_T = \f{\Gamma\big( \f{1-\omega}{2+2\omega} \big)}{\Gamma\big( \f{1}{1+\omega} \big)}
+ \f{\Gamma\big( \f{3+\omega}{2+2\omega} \big)}{\Gamma\big( \f{2+\omega}{1+\omega} \big)}
= \f{3-\omega}{2} \cdot \f{\Gamma\big( \f{1-\omega}{2+2\omega} \big)}{\Gamma\big( \f{1}{1+\omega} \big)}.
\ee
The simplification comes from $(3+\omega)/(2+2\omega) = (1-\omega)/(2+2\omega) + 1$, $(2+\omega)/(1+\omega) = 1/(1+\omega) + 1$, and using the standard relation $\Gamma(z+1) = z \Gamma(z)$.

Then, since the initial conditions are given in terms of the classical solution \eqref{befbncw-1+1}, this can be used to fix $C,D$ by requiring the solutions match in the pre-bounce era when LQC effects are negligible, giving
\beq
A = C - \sqrt\f{\pi}{4\alpha} \, \Gamma_T D, \qquad B = D,
\ee
or equivalently,
\beq
C = A + \sqrt\f{\pi}{4\alpha} \, \Gamma_T B, \qquad
D = B.
\ee

Since the post-bounce form for $\epsilon(t)$ is obtained in the late time $t\gg1/\sqrt{6\pi G\rho_{c}}$ limit of \eqref{tmodes_prp},
\begin{align}
\epsilon(t) =&\: \left(C + \sqrt\f{\pi}{4\alpha} \, \Gamma_T D \right) (\alpha t^2)^\f{1}{3+3\omega} \nonumber \\ &\: \qquad \quad
- \f{D}{\sqrt\alpha} \cdot \f{1+\omega}{1-\omega} \cdot (\alpha t^2)^{-\f{1-3\omega}{6+6\omega}},
\end{align}
it then follows that, given some pre-bounce classical solution \eqref{befbncw-1+1}, the post-bounce solution for $\epsilon(t)$ is obtained substituting $A,B$ for $C,D$ in the late time limit,
\begin{align}
\epsilon(t) =&\: \left(A + \sqrt\f{\pi}{\alpha} \, \Gamma_T B \right) (\alpha t^2)^\f{1}{3+3\omega} \nonumber \\ &\: \qquad \quad
- \f{B}{\sqrt\alpha} \cdot \f{1+\omega}{1-\omega} \cdot (\alpha t^2)^{-\f{1-3\omega}{6+6\omega}}.
\end{align}
The first term gains a new contribution $\sqrt{\pi/\alpha} \, \Gamma_T B$, while the second term only changes by an overall sign (an unimportant phase), so in a scattering-type picture that compares the early- and late-time solutions, the LQC bounce can be understood to generate a transfer from the $B$ mode to the $A$ mode. This transfer plays an important role, since for $-1 < \omega < 1$ it is the $B$ mode that grows in a contracting universe, but then decays in an expanding universe. Therefore, if both modes are initially small (as is the case if the quantum vacuum state is the initial condition in the far past before the mode exits the horizon), then for $-1 < \omega < 1$ it is only the $B$ mode that will grow and can become observationally relevant. But after the bounce, the $B$ mode decays away, so for it to remain observationally relevant, there must be a transfer from the $B$ mode to the $A$ mode around the bounce, which is exactly what happens; the amplitude of the transfer depends on $\Gamma_T$ that in turn depends on $\omega$.

\subsection{Equation of state $\omega= 1$}

The $\omega = 1$ case must be handled separately (note the division by $1-\omega$ in some of the expressions above), but it is nonetheless straightforward to extend the results to $\omega = 1$ by following exactly the same steps.

For $\omega=1$, the classical solution \eqref{tmodes_apx} is
\begin{equation}
\epsilon_{\rm cl}(t) = A (\alpha t^2)^\f{1}{6}-\f{B}{\sqrt\alpha} (\alpha t^2)^\f{1}{6} \ln \sqrt\alpha|t|,
\label{om1cls}
\end{equation}
where $A, B$ are to be fixed by initial conditions given well before the bounce.

Next, to obtain the solution to the LQC effective equation \eqref{tmodes_evo} for $\epsilon(t)$, the integral in \eqref{tmodes_prp} for $\omega=1$ gives
\begin{equation*}
\frac{1}{\sqrt\alpha} \ln(\sqrt{\alpha} \, t+\sqrt{\alpha t^{2}+1}) +
\frac{t}{\sqrt{\alpha t^{2}+1}},
\end{equation*}
so in the $t\ll-1/\sqrt{6\pi G\rho_{c}}$ limit, the solution for $\epsilon(t)$ to the LQC effective equation \eqref{tmodes_evo} tends to
\beq
\!\! \epsilon(t) \!=\! 
\Big( \! C - \f{1+\ln 2}{\sqrt\alpha} D \! \Big) (\alpha t^2)^\f{1}{6} 
\!-\! \frac{D}{\sqrt{\alpha}} (\alpha t^2)^\f{1}{6} \ln \sqrt\alpha |t|.
\label{om1eff}
\ee
Matching to the classical solution in this limit gives
\begin{equation}
C =A + \f{1+\ln 2}{\sqrt\alpha} B, \qquad D =B,
\end{equation}
and this means that in the far future after the LQC bounce, for $t\gg1/\sqrt{6\pi G\rho_{c}}$, in terms of $A,B$,
\beq
\!\! \epsilon(t) \!=\! 
\Big( \! A + \f{2+\ln 4}{\sqrt\alpha} B \! \Big) (\alpha t^2)^\f{1}{6} 
\!+\! \frac{B}{\sqrt{\alpha}} (\alpha t^2)^\f{1}{6} \ln \sqrt\alpha |t|.
\ee
As for other values of $\omega$, there is a transfer from the $B$ mode to the $A$ during the bounce, and the qualitative results are all very similar.

\section{Tensor-to-scalar ratio}
\label{sr}

By combining the results of the previous section with earlier work studying super-horizon scalar perturbations in effective LQC \cite{Wilson-Ewing:2015sfx}, we can now calculate how the LQC bounce modifies the tensor-to-scalar ratio $r$, that compares the amplitudes of the power spectra of tensor and scalar perturbations:
\begin{equation}
r = 64\pi G\frac{\abs{\mathcal{T}}^{2}}{\abs{\mathcal{R}}^{2}},
\end{equation}
where $\mathcal{T} = \epsilon/a(t)$ and $\mathcal{R}$ is the comoving curvature perturbation; $r$ has a current observational upper bound of $r < 0.044$ \cite{Tristram:2020wbi}.

To simplify the calculation, we will consider modes that are not only super-horizon around the bounce, but are also super-horizon for a sufficiently long time before the bounce during the classical regime of the contracting pre-bounce phase. (This assumption is typically expected for the modes that are observationally relevant today in cosmological scenarios where the scale-invariance of the cosmological perturbations is generated in a contracting universe like the ekpyrotic and matter bounce scenarios. Note that this assumption can easily be relaxed, so long as the LQC effective equations can be trusted during the bounce; otherwise a fully quantum description is required.)

Starting in the pre-bounce contracting era, at a time when the classical solution \eqref{befbncw-1+1} is a good approximation,
\beq
\mathcal{T}_- = A+\f{B}{\sqrt\alpha} \cdot \f{1+\omega}{1-\omega} \cdot (\alpha t^2)^{-\f{1-\omega}{2+2\omega}}.
\ee
Typical initial conditions will be such that the two terms, $A$ and $(B/\sqrt\alpha) \cdot (\alpha t^2)^{-(1-\omega)/(2+2\omega)}$ (neglecting the term $(1+\omega)/(1-\omega)$ of order 1) are of approximately the same order of magnitude, so in the classical limit where $\alpha t^2 \gg 1$, it follows that for $-1 < \omega < 1$, $|B|/\sqrt\alpha \gg |A|$ while for $\omega \geq 1$, then $|A| \gg |B|/\sqrt\alpha$ (note that the case $\omega=1$ needs to be handled separately, and also gives $|A| \gg |B|/\sqrt\alpha$ for $\alpha t^2$ sufficiently larger than 1).

Since the early universe was radiation-dominated, no matter the equation of state $\omega$ during the bounce, a reasonably short time after the bounce the equation of state in the expanding universe must become $\omega=1/3$, in which limit the two modes of $\mathcal{T}$ will correspond to a constant mode and a decaying mode. It is only the constant mode that will be observationally relevant, so at late times (and assuming a smooth adiabatic transition from some fixed $\omega$ during the LQC bounce to a potential reheating phase where $\omega \to 1/3$, in the case that $\omega \neq 1/3$ initially, so that there is no transfer between the constant and time-dependent modes in $\mathcal{T}$)
\beq
\mathcal{T}_+ \approx A + \sqrt\f{\pi}{\alpha} \, \Gamma_T B,
\ee
where only the constant mode is shown. As explained above, depending on the value of $\omega$ in the contracting pre-bounce branch, typically one of $A$ or $B/\sqrt\alpha$ will be much larger than the other.

To compare this to scalar modes, it is sufficient to notice that the full solution for super-horizon $\mathcal{T}$, including LQC effects, is simply obtained by dividing \eqref{tmodes_prp} by $a(t)$, giving
\beq
\mathcal{T} = C + D \int \f{dt}{a(t)^3} \left( 1 + \f{\rho}{\rho_c} \right),
\ee
while the full solution for super-horizon $\mathcal{R}$, including LQC effects, is \cite{Wilson-Ewing:2015sfx}
\beq
\mathcal{R} = C + D \int \f{dt}{a(t)^3} \left( 1 - \f{\rho}{\rho_c} \right),
\ee
so the only difference is a relative sign. As a result, all of the calculations for super-horizon scalar modes are essentially identical, up to some sign changes, to the calculations carried out Secs.~\ref{sbounce} and \ref{sr} for super-horizon tensor modes. Ultimately, the only difference is a change in the combination of Gamma functions that appear; for scalar modes
\beq
\Gamma_S = \f{\Gamma\big( \f{1-\omega}{2+2\omega} \big)}{\Gamma\big( \f{1}{1+\omega} \big)}
- \f{\Gamma\big( \f{3+\omega}{2+2\omega} \big)}{\Gamma\big( \f{2+\omega}{1+\omega} \big)}
= \f{1+\omega}{2} \cdot \f{\Gamma\big( \f{1-\omega}{2+2\omega} \big)}{\Gamma\big( \f{1}{1+\omega} \big)}.
\ee
Otherwise, all of the calculations carry through without change.

Then, assuming that the initial conditions for $\mathcal{R}$ are given by
\beq
\mathcal{R}_- = A_S + \f{B_S}{\sqrt\alpha} \cdot \f{1+\omega}{1-\omega} \cdot (\alpha t^2)^{-\f{1-\omega}{2+2\omega}},
\ee
where we typically expect that $|B|/\sqrt\alpha \gg |A|$ for $-1 < \omega < 1$, and the opposite for $\omega \geq 1$, the post-bounce solution will be
\beq
\mathcal{R}_+ \approx A_S + \sqrt\f{\pi}{\alpha} \, \Gamma_S B_S,
\ee
again only keeping the observationally relevant constant mode.

Then, the values for the tensor-to-scalar ratio in the pre-bounce and post-bounce limits are given by
\beq
r_\pm = 64\pi G\frac{\abs{\mathcal{T}_\pm}^{2}}{\abs{\mathcal{R}_\pm}^{2}}.
\ee
Now, we use the assumption (discussed above) that $|B|/\sqrt\alpha \gg |A|$ for $-1 < \omega < 1$ and $|A| \gg |B|/\sqrt\alpha$ for $\omega \geq 1$ (note that we use this assumption also for the calculation of $r_-$, since $r_-$ is taken as the value of $r$ a short time pre-bounce where LQC effects are still negligible, but $t$ is sufficiently close to zero for the smaller mode to be negligible).

With this assumption, for $-1<\omega < 1$,
\beq
\f{r_+}{r_-} = \left( \f{\Gamma_T}{\Gamma_S} \right)^2 = \left( \f{3-\omega}{1 + \omega} \right)^2,
\ee
while $r_+ = r_-$ for $\omega \geq 1$.

\begin{figure}
\centering
\includegraphics[width = \linewidth]{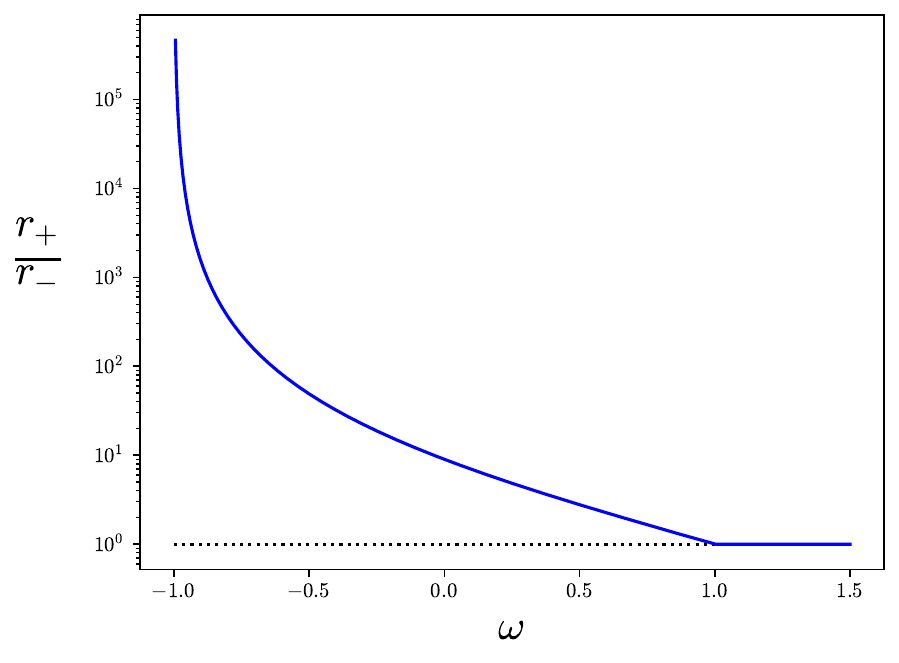}
\caption{This figure shows how, assuming a constant equation of state $\omega = p/\rho$, the ratio of the tensor-to-scalar ratio before and after the LQC bounce depends on $\omega$.  The dotted line shows $r_+=r_-$, and the solid blue line shows how $r$ is amplified by the LQC bounce for $-1 < \omega < 1$, and is unchanged for $\omega \geq 1$.}
\label{r_new}
\end{figure}

A plot of $r_{+}/r_{-}$ as a function of $\omega$ is shown in Fig.~\ref{r_new}, notice the amplification of the tensor-to-scalar ratio across the bounce for all $\omega<1$.

(It is worth noting that in previous work a similar calculation was carried out, but for a different effective equation for the tensor mode \cite{Cailleteau:2012fy}. Unsurprisingly, the result is different \cite{Wilson-Ewing:2015sfx}, with in that case $r_+/r_- = 4\omega^{2}/(1+\omega)^{2}$ for $-1 < \omega < 1$; while again $r_+ = r_-$ for $\omega \geq 1$. In the upcoming Discussion, we will argue that the effective equation derived using the separate universe approach should be preferred on physical grounds.)

\section{Discussion}
\label{discuss}

Quantization ambiguities arise in many contexts in quantum gravity. One of the most important quantization ambiguities that complicates making contact with observations of the early universe concerns the choice of quantum corrections to the mass function in the equations of motion for scalar and tensor cosmological perturbations; comparisons of different choices have been explored in LQC \cite{Iteanu:2022zha, Li:2023res, Li:2024xxz, Guillen:2026num, Jamil:2026lgt}.
The separate universe approach is based on the causality condition that interactions should be negligible for super-horizon Fourier modes, and that therefore these modes can be accurately modelled by a lattice of non-interacting homogeneous spacetimes, from which the equations of motion for the long-wavelength modes can be extracted---and this uniquely fixes the mass function and its quantum corrections.

Applying this process to LQC is a way to select a physically preferred choice, based on causality, for the mass function in the equations of motion for scalar and tensor cosmological perturbations, and in this way resolve the ambiguity concerning the choice of quantum corrections to the mass function that is otherwise present. The resulting LQC effective equations that are preferred by this causality requirement are shown in \eqref{scal} for super-horizon scalar perturbations (see \cite{Wilson-Ewing:2015sfx}), and in \eqref{tmodes_evo} for super-horizon tensor perturbations.

After deriving the LQC effective equation for super-horizon tensor perturbations, we computed how tensor perturbations evolve across the bounce, showing that there is a transfer from the time-dependent mode to the constant mode during the bounce. We also showed that for an equation of state $-1 < \omega < 1$, the tensor-to-scalar ratio $r$ is amplified by a factor of $(3-\omega)^2/(1+\omega)^2$ during the LQC bounce, while $r$ is unchanged if $\omega \geq 1$. Given the strong observational constraint on $r$ of $r < 0.044$~\cite{Tristram:2020wbi}, in cosmological scenarios like the matter bounce where the scale-invariant perturbations are generated in a contracting universe (except for ekpyrosis which does not generate significant tensor perturbations), this amplification effect for $-1 <\omega < 1$ is likely to rule out smaller values of $\omega$ during the LQC bounce, although this must ultimately be checked on a case-by-case basis.

While the separate universe approach captures the physics of super-horizon modes, it is not applicable to shorter wavelength modes. Despite this limitation, it is worth keeping in mind that we already have an excellent description of short-wavelength modes everywhere that LQC effects are negligible (which is nearly everywhere), based on the standard techniques of QFT on a curved classical background. Therefore, the only missing piece is a description of short-wavelength modes during the LQC bounce. Since the curvature scale is Planckian at the bounce, it follows that Fourier modes that are sub-horizon during the LQC bounce are in fact trans-Planckian: they have a wavelength that is shorter than $\lp$. Even before considering the question of dynamics, this fact immediately raises the question of whether such modes are allowed or not \cite{Weiss:1985vw, Jacobson:1999zk}: is there an ultraviolet cutoff for the allowed possible wavelengths of cosmological perturbations? This is an important question for future work, but one that cannot be answered by the separate universe framework; a different approach will be needed.

\acknowledgments

I. J. acknowledges the support of the Natural Sciences and Engineering Research Council of Canada (NSERC), funding reference number RGPIN-2024-03851, and
E. W.-E. acknowledges the support of the Natural Sciences and Engineering Research Council of Canada (NSERC), funding reference number RGPIN-2023-04121.

\raggedright

\end{document}